\documentclass[journal]{IEEEtran}
\IEEEoverridecommandlockouts
\usepackage{cite}
\usepackage{amsmath,amssymb,amsfonts}
\usepackage{graphicx}
\usepackage{textcomp}
\usepackage{xcolor}
\usepackage{amsfonts}
\usepackage{bm}
\usepackage{comment}
\usepackage{booktabs}
\usepackage{algorithm}
\usepackage{algorithmic}
\usepackage{multirow,bm,bbm,array,setspace}
\usepackage{textcomp}
\usepackage{psfrag}
\usepackage{pstricks,enumerate}
\usepackage{bbm,subfigure}
\usepackage{dblfloatfix}

\usepackage{pifont}

\usepackage{amsmath,amssymb}
\usepackage{tikz}
\usetikzlibrary{positioning}

\usepackage{array}

\makeatletter
\newcommand{\distas}[1]{\mathbin{\overset{#1}{\kern\z@\sim}}}%
\newsavebox{\mybox}\newsavebox{\mysim}
\newcommand{\distras}[1]{%
  \savebox{\mybox}{\hbox{\kern1pt$\scriptstyle#1$\kern1pt}}%
  \savebox{\mysim}{\hbox{$\sim$}}%
  \mathbin{\overset{#1}{\kern\z@\resizebox{\wd\mybox}{\ht\mysim}{$\sim$}}}%
}
\makeatother
\ifCLASSINFOpdf
\else
\fi

\newcommand{\hh}{\mathrm{H}}
\newcommand{\T}{\mathrm{T}}

\newtheorem{theorem}{Theorem}

\begin{document}

\title{
Lagrangian Duality of Capacity Regions of Broadcast and Multiple-Access Channels 

\author{Kaiming Shen and Wei Yu
}
\thanks{Manuscript submitted to \emph{IEEE Transactions on Information 
Theory} on December 28, 2026. 
The materials in this paper will be presented in part at the \emph{IEEE Information Theory Workshop (ITW)}, Munich, Germany, April 2027. 
Kaiming Shen is with School of Science and Engineering, Chinese University of Hong Kong (Shenzhen), China. (email: shenkaiming@cuhk.edu.cn) 
Wei Yu is with the Electrical and Computer Engineering Department, University of Toronto, Canada. (email: weiyu@ece.utoronto.ca)
The work of Kaiming Shen was supported by the NSFC under Grant 12426306.
The work of Wei Yu was supported by NSERC Discovery Grant RGPIN-2023-04697.
}
}

\maketitle
\thispagestyle{empty}

\begin{abstract}
The duality between the capacity regions of the Gaussian vector broadcast
channel (BC) and its reciprocal multiple-access channel (MAC) is a central
result in multiuser information theory. In this paper, we show that this
uplink-downlink duality is intimately related to Lagrangian duality in
optimization.  Although for the case of sum capacity, a Lagrangian duality
interpretation of the BC-MAC duality has previously been found based on 
a minimax characterization of the sum capacity, the minimax formulation 
cannot be readily extended to the weighted-sum-capacity case. 
Instead, by analyzing the Karush-Kuhn-Tucker (KKT) conditions of the BC 
weighted-sum-capacity maximization problem, this paper shows that a 
layer-wise Lagrangian duality interpretation of the weighted sum capacity 
duality of the BC and the MAC can be established, where the Lagrangian 
multipliers with respect to the interference-plus-noise term are 
identified as the optimal input covariance matrices of the dual MAC, 
and vice versa. This Lagrangian interpretation yields a new transform 
(termed the KKT inverse-difference transform) from the optimal transmit 
covariance matrices of the reciprocal MAC to the optimal dirty-paper-coding 
covariances of the BC, without requiring channel whitening and singular-value 
decomposition as in the classical covariance transform. For the special case 
of sum capacity, this new Lagrangian interpretation can be connected to the 
minimax formulation of the BC sum capacity via a sensitivity analysis. 
Finally, the layer-wise Lagrangian interpretation and the KKT inverse-difference 
transform are extended to the BC with generalized linear covariance constraints.
\end{abstract}


\section{Introduction}
\label{sec:intro}


The capacity-region duality between the Gaussian vector broadcast channel (BC) 
and its reciprocal multiple-access channel (MAC) allows a nonconvex downlink 
weighted sum-rate maximization problem to be recast into a convex uplink problem. 
In the existing literature, this capacity-region duality result is established
based on a highly nontrivial covariance matrix transform \cite{Vishwanath2003,ViswanathTse2003}.
This paper aims to reinterpret uplink-downlink duality 
via Lagrangian duality in optimization.

For the special case of sum capacity, a Lagrangian duality interpretation of 
the BC-MAC duality has been established in \cite{Yu2006}, but the technique of
\cite{Yu2006} cannot be readily extended to the general weighted-sum-capacity 
case. The key finding of this paper is a layer-wise Lagrangian interpretation of 
the BC-MAC weighted-sum-capacity duality.  This interpretation yields a new
covariance transform between the dirty-paper-coding (DPC) covariance matrices 
of the BC and the optimal transmit covariance matrices of the reciprocal MAC,
based on the Karush-Kuhn-Tucker (KKT) conditions of the respective 
weighted-sum-capacity maximization problems, 
which is more efficient than the classical covariance transform.

This paper is inspired by the connection between the BC-MAC duality and
Lagrangian duality for the sum-capacity case based on the least-favorable-noise
minimax formulation \cite{Yu2006}. This formulation exploits the fact that
the BC capacity region depends only on the marginal distributions of the receiver
noises 
\cite{Sato1978}. For the Gaussian vector BC, one can therefore correlate the
receiver noises arbitrarily while fixing their marginals. 
Minimizing the resulting mutual information over all
admissible joint noise covariance matrices gives a least-favorable-noise
outer bound, which turns out to also be achievable. 
At the sum-capacity point, a particularly interesting observation is that the Lagrange
multiplier associated with the block-diagonal marginal-noise constraint corresponds to the optimal input covariance matrix of the reciprocal MAC \cite{Yu2006}. 
Similarly, the Lagrange multipliers of the BC transmit covariance constraints correspond to the noise covariance of the reciprocal MAC channel. This connection between uplink-downlink duality and Lagrangian duality also extends to BC with generalized linear constraints \cite{Yu2006,YuLan2007,Zhang2012}.

It is natural to ask whether a similar Lagrangian structure can be established for the more general weighted sum-capacity case, but it is not obvious how this can be done. This is because the minimax formulation of \cite{Yu2006} is specific to the sum capacity, and it does not generalize to the capacity region of the BC. The minimax formulation is easier to analyze, because there is a single mutual information expression, a single least-favorable noise covariance matrix, and a single block-diagonal marginal-noise constraint. In contrast, the weighted-sum-capacity problem involves multiple ordered DPC layers; each layer has its own effective noise (i.e., the interference-plus-noise) covariance; these effective noise covariance matrices depend on the transmit covariance matrices of higher-priority layers. In other words, the single-layer multiplier-to-covariance relation for the sum-capacity does not readily carry over to the multiple-layer weighted sum-capacity case. 

The goal of this paper is to develop a layer-wise Lagrangian interpretation of the weighted BC-MAC duality. The key step is to regard the effective noise covariance of each DPC layer as an explicit optimization variable in the BC problem (even though it is algebraically determined by the transmit covariance matrices of the higher-priority layers). This step is crucial as it allows 
the KKT conditions of the weighted sum-rate maximizations for BC and MAC to acquire certain symmetry. In fact, the Lagrangian multiplier associated with the effective noise covariance constraint of each layer of the BC becomes the scaled input covariance of the dual MAC. 

This layer-wise Lagrangian interpretation produces a more principled way of deriving the optimal BC covariance structure from the solution of the convex MAC problem. The stationarity condition of each MAC effective noise constraint identifies the corresponding Lagrangian multiplier as a scaled difference of the inverses of two successive MAC effective noise covariance matrices; the BC input covariance can then be directly obtained from that difference; we refer to this method as the KKT inverse-difference transform. 
In contrast, the classical covariance transform of \cite{Vishwanath2003} is based on 
noise whitening of the MAC and a singular-value decomposition of the whitened channels. 
The classical method does not take advantage of the optimality conditions of the MAC and BC covariances, thus resulting in more complicated expressions.

For the special case of sum capacity, it turns out that the Lagrangian multiplier associated with the effective noise covariance constraint in each DPC layer coincides with the corresponding diagonal block of the block-diagonal Lagrangian multiplier in the least-favorable-noise minimax formulation \cite{Yu2006}. In fact, both the layer-wise Lagrangian multiplier and the block-diagonal Lagrangian multiplier characterize the sensitivity of the sum capacity with respect to a perturbation of marginal noise covariance at each BC receiver. Thus, the Lagrangian duality result of this paper can be reconciled with that of the minimax formulation in \cite{Yu2006} for sum capacity. 

Furthermore, the layer-wise Lagrangian interpretation and the KKT inverse-difference transform can be extended to generalized linear covariance constraints (e.g., per-antenna and group-antenna power constraints). The reciprocal MAC problem then admits a minimax structure in which a convex combination of the matrices in the input constraints of the BC plays the role of the noise covariance in the MAC.

The remainder of this paper is organized as follows. Section \ref{sec:channel model} describes the weighted-sum-capacity problems of the Gaussian vector BC and its reciprocal MAC under the total power constraint. Section \ref{sec:dual} states the layer-wise Lagrangian interpretation of the BC-MAC duality. Section \ref{sec:proof} contains the proof of this main result. 
Section \ref{sec:transform} develops 
the KKT inverse-difference transform for mapping the MAC input covariance to the BC input covariance using the layer-wise Lagrangian duality. Section \ref{sec:Sato} explores the connection to least-favorable-noise minimax formulation for the special case of sum capacity. Section \ref{sec:extension} extends both the layer-wise Lagrangian interpretation of the BC-MAC duality and the KKT inverse-difference transform to BC with generalized linear covariance constraints. Finally, Section \ref{sec:conclusion} concludes the paper.

\emph{Notation:} We use $\mathbb{C}^{n\times m}$ to denote the set of $n\times m$ complex matrices, $\mathbb{H}^{n}$ to denote the set of $n\times n$ Hermitian matrices, and $\mathbb{H}^{n}_{+}$ to denote the subset of positive semidefinite matrices. We use $(\cdot)^{\T}$ for transpose, and $(\cdot)^{\hh}$ for the Hermitian transpose. We write $A \succeq 0$ to indicate that the Hermitian matrix $A$ is positive semidefinite. For a square matrix $A$, $A^{-1}$ denotes the matrix inverse, $A^{\frac{1}{2}}$ denotes the Hermitian square root, $(A)_{ii}$ denotes its $i$-th diagonal entry, and $[A]_{ii}$ denotes its $i$-th diagonal block. The trace and determinant are denoted by $\mathrm{Tr}(\cdot)$ and $|\cdot|$, respectively; $I_N$ denotes the $N\times N$ identity matrix, and $0$ the zero matrix. We use $\mathrm{blkdiag}(\cdot)$ to denote a block-diagonal matrix; for a block matrix $X$, $P_{\mathrm{blk}}(X)$ denotes the projection of $X$ onto its prescribed block-diagonal blocks. We use $\mathcal{CN}(m,\Sigma)$ to denote a circularly symmetric complex Gaussian random vector with mean $m$ and covariance $\Sigma$. We use $e_j$ to denote the $j$-th standard basis vector in $\mathbb C^M$, i.e., the column vector with a unit entry at position $j$ and zeros elsewhere. All logarithms in this paper are base $e$.

\section{Weighted Sum Capacities of BC and MAC}
\label{sec:channel model}

\subsection{Broadcast Channel}

Consider a Gaussian vector BC with a transmitter sending independent messages
to $k$ receivers. The transmitter is equipped with $M$ antennas and the $i$-th 
receiver is equipped with $N_i$ antennas. The channel is modeled as 
\begin{equation}
\label{BC:input-output:1}
Y_i = G_iX+Z_i,\quad \forall i=1,\ldots,k,
\end{equation}
where $Y_i\in\mathbb C^{N_i}$ is the received signal at receiver $i$, $G_i\in\mathbb C^{N_i\times M}$ is the channel matrix, $X\in\mathbb C^{M}$ is the transmit signal, and $Z_i\sim\mathcal{CN}(0,I_{N_i})$ is the additive Gaussian noise. 

The capacity region $\mathcal C_{\mathrm{BC}}$ of the Gaussian vector BC is achieved with DPC with Gaussian inputs \cite{Weingarten2006}. The DPC rate region is obtained by 
splitting $X = \sum_{i}X_i$, where $X_i\in\mathbb C^M$ is the transmit signal intended for receiver $i$ with covariance matrix 
\begin{equation}
\label{def:S}
S_i = \mathbb E[X_iX^\hh_i].
\end{equation}
Let $\beta_i\ge0$ denote the weight of receiver $i$ related to its priority. 
Without loss of generality, we assume that
\begin{equation}
\label{weight order}
\beta_1\ge\beta_2\ge\cdots\ge\beta_k>0.
\end{equation}
We maximize the weighted sum rate 
\begin{equation}
\label{BC:prob}
\max \;
\sum^k_{i=1}\beta_iR_i.
\end{equation}
To avoid trivial cases, the users with zero channels or zero weights are removed.

Assuming Gaussian inputs $X_i$ and with a DPC order consistent with the 
nonincreasing order of the receiver weights:
\begin{equation}
\label{DPC order}
X_1 \rightarrow X_2 \rightarrow \cdots \rightarrow X_k,
\end{equation}
i.e., $X_m$ is treated as ``dirt'' in the encoding of $X_i$ whenever $m<i$, so $X_m$ does not cause interference to the transmission of $X_i$, the effective noise covariance at receiver $i$ is
\begin{equation}
\label{def:D}
D_i = I_{N_i} + \sum_{m>i} G_iS_mG_i^\hh.
\end{equation}
The DPC achievable rate for each user is
\begin{align}
R_i = \log\bigl|D_i + G_iS_iG^\hh_i\bigr| - \log\bigl|D_i\bigr|.
\end{align}
Under a normalized total power constraint, 
the weighted-sum-capacity problem for the BC \eqref{BC:prob} can now be specified as
\begin{equation}
\label{BC:WSR prob}
\begin{aligned}
\underset{\bm S,\,\bm D}{\text{maximize}} &\quad \sum\nolimits_{i}\beta_i\Bigl(\log\bigl|D_i + G_iS_iG^\hh_i\bigr| - \log\bigl|D_i\bigr|\Bigr)\\
\text{subject to} 
  &\quad\,S_i\succeq 0,\quad \forall i\\
  &\quad\,D_{i} = I_{N_i} + \sum_{m>i} G_iS_mG^\hh_i,\quad \forall i\\
&\quad\sum\nolimits_{i}\operatorname{Tr}(S_i)\le 1.\\
\end{aligned}
\end{equation}
Here, $\bm S = \{S_1,\cdots,S_k\}$ and $\bm D = \{D_1,\cdots,D_k\}$ are treated as separate optimization variables, even though each $D_i$ completely depends on the $\{S_m\}_{m>i}$ of the higher DPC layers. Note that \eqref{BC:WSR prob} is a nonconvex optimization problem. 

\subsection{Reciprocal Multiple-Access Channel}

The reciprocal Gaussian vector MAC is obtained by reversing the BC channel matrices $G_i$, so that there are now $k$ transmitters and a common receiver. The $i$-th transmitter is equipped with $N_i$ antennas while the common receiver is equipped with $M$ antennas. The channel model is
\begin{equation}
\widetilde Y = \sum_{i=1}^k G_i^\hh \widetilde X_i+\widetilde Z,
\end{equation}
where $\widetilde Y\in\mathbb C^M$ is the received signal, $\widetilde X_i\in\mathbb C^{N_i}$ is the transmit signal from transmitter $i$, and $\widetilde Z\sim \mathcal{CN}(0,I_M)$ is the additive Gaussian noise. The input covariance matrix of transmitter $i$ is
\begin{equation}
\label{def:W}
W_i
=
\mathbb E[\widetilde X_i\widetilde X_i^\hh].
\end{equation}
The capacity region $C_{\rm MAC}$ of the reciprocal MAC is characterized by weighted sum rate maximization with the same set of weights $\{\beta_i\}^k_{i=1}$:
\begin{equation}
\label{MAC:prob}
\max\; 
\sum^k_{i=1}\beta_i\widetilde R_i,
\end{equation}
where the rate of each user is achieved by successive interference cancellation (SIC) 
with Gaussian inputs $\widetilde{X}_i$ and an SIC order consistent with the nondecreasing order of the weights:
\begin{equation}
\label{SIC order}
\widetilde{X}_k \rightarrow \cdots \rightarrow \widetilde{X}_2 \rightarrow \widetilde{X}_1,
\end{equation}
i.e., the signals $\{\widetilde X_m\}_{m>i}$ are decoded and removed from $\widetilde{Y}$ before decoding $\widetilde{X}_i$. Thus, the effective noise covariance for $\widetilde{X}_i$ is 
\begin{equation}
\label{def:E}
{E}_i = I_M + \sum_{m< i}G^\hh_m W_m G_m.
\end{equation}
The achievable rate $\widetilde{R}_i$ is then computed as
\begin{equation}
\widetilde R_{i} = \log\bigl|{E}_i + G^\hh_i W_i G_i\bigr| - \log\bigl|{E}_{i}\bigr|.
\end{equation}
In this case, the problem \eqref{MAC:prob} can be formulated as
\begin{equation}
\label{MAC:WSR prob}
\begin{aligned}
\underset{\bm W,\, \bm{E}}{\text{maximize}}&\quad \sum\nolimits_{i}\beta_i\Bigl(\log\bigl|{E}_i + G^\hh_i W_i G_i\bigr| - \log\bigl|{E}_{i}\bigr|\Bigr)\\
  \text{subject to} 
  &\quad\,W_i\succeq 0,\quad\forall i\\
  &\quad\,{E}_i = I_M + \sum\nolimits_{m< i}G^\hh_m W_m G_m,\quad\forall i\\
  &\quad\sum\nolimits_{i}\operatorname{Tr}(W_i)\le 1,
\end{aligned}
\end{equation}
where $\bm W = \{W_1,\cdots,W_k\}$, $\bm E = \{E_1,\cdots,E_k\}$. 
Defining
\begin{equation}
\label{omega}
\omega_k=\beta_k,\quad\omega_i=\beta_i-\beta_{i+1},\quad \forall i\le k-1,
\end{equation}
the objective function in \eqref{MAC:WSR prob} can be rewritten as
\begin{equation}
\label{MAC:new concave obj}
\sum^k_{i=1}\omega_i\log\Biggl|I_M + \sum_{m\le i}G^\hh_m W_m G_m\Biggr|.
\end{equation}
Since each $\omega_i\ge0$, \eqref{MAC:WSR prob} is a convex optimization problem. 
The goal of this paper is to establish a Lagrangian duality relationship between
\eqref{BC:WSR prob} and \eqref{MAC:WSR prob}.


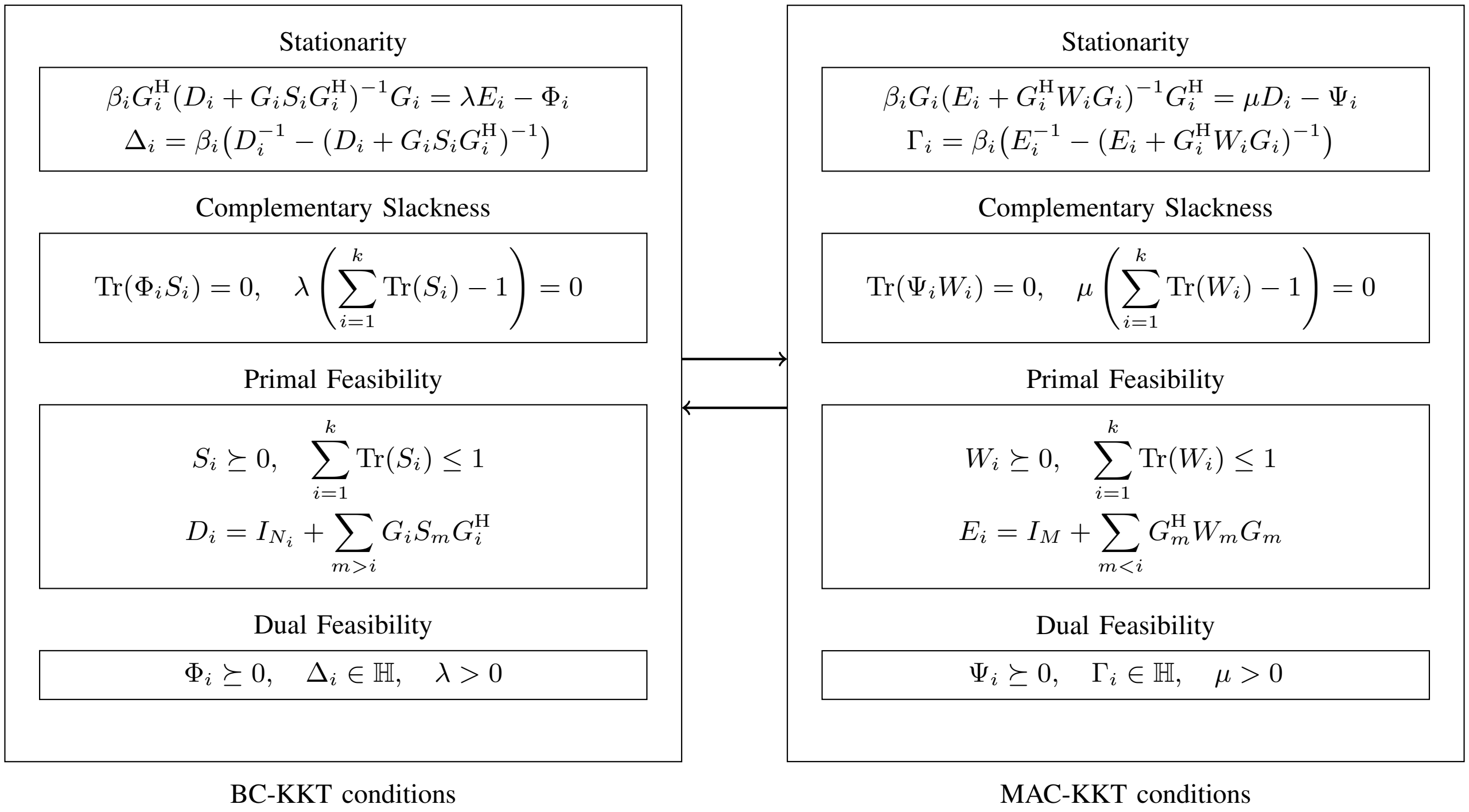
\begin{figure*}[t]
\small
\centering
\begin{tikzpicture}[
    arrow/.style={->,thick},
    subbox/.style={
        draw, rectangle,
        align=center,
        inner sep=4pt,
        minimum width=7.0cm,
    },
    outerbox/.style={draw, rectangle, inner sep=8pt},
    labelbox/.style={font=\small}
]
\usetikzlibrary{matrix,fit,positioning}
\matrix[
    matrix of nodes,
    nodes={subbox},
    row sep=20pt,
    inner ysep=12pt,
    nodes in empty cells=false,
    anchor=center
] (LeftMat) {
$\displaystyle
\begin{gathered}
\beta_iG^\hh_i(D_i + G_iS_iG^\hh_i)^{-1}G_i = \lambda {E}_i - \Phi_i\\
\Delta_i = \beta_i\bigl(D^{-1}_i-(D_i + G_iS_iG^\hh_i)^{-1}\bigr)
\end{gathered}
$ \\
$\displaystyle
\mathrm{Tr}(\Phi_i S_i)=0,\quad \lambda\left(\sum_{i=1}^k \mathrm{Tr}(S_i)-1\right)=0
$ \\
$\displaystyle
\begin{gathered}
S_i\succeq0,\quad \sum^k_{i=1}\operatorname{Tr}(S_i)\le 1\\
D_i = I_{N_i} + \sum_{m>i} G_iS_mG_i^\hh
\end{gathered}
$ \\
$\displaystyle
\Phi_i\succeq0,\quad \Delta_i\in\mathbb H, \quad \lambda>0
$\\
};
\node[outerbox, fit=(LeftMat)] (LeftOuter) {};
\node[below=4pt of LeftOuter] {\small BC-KKT conditions};
\node[labelbox, above=0.2pt of LeftMat-1-1] {Stationarity};
\node[labelbox, above=0.2pt of LeftMat-2-1] {Complementary Slackness};
\node[labelbox, above=0.2pt of LeftMat-3-1] {Primal Feasibility};
\node[labelbox, above=0.2pt of LeftMat-4-1] {Dual Feasibility};

\matrix[
    matrix of nodes,
    nodes={subbox},
    row sep=20pt,
    inner ysep=12pt,
    nodes in empty cells=false,
    right=5.4cm of LeftMat,
    anchor=center
] (RightMat) {
$\displaystyle
\begin{gathered}
\beta_iG_i({E}_i+G^\hh_iW_iG_i)^{-1}G^\hh_i = \mu D_i-\Psi_i\\
\Gamma_i = \beta_i\bigl({E}^{-1}_i-({E}_i + G^\hh_iW_iG_i)^{-1}\bigr)
\end{gathered}
$ \\
$\displaystyle
\mathrm{Tr}(\Psi_i W_i)=0,\quad \mu\left(\sum_{i=1}^k \mathrm{Tr}(W_i)-1\right)=0
$ \\
$\displaystyle
\begin{gathered}
W_i\succeq0,\quad \sum^k_{i=1}\operatorname{Tr}(W_i)\le 1\\
{E}_i = I_M + \sum_{m< i}G^\hh_m W_m G_m
\end{gathered}
$ \\
$\displaystyle
\Psi_i\succeq0,\quad \Gamma_i\in\mathbb H, \quad \mu>0
$\\
};
\node[outerbox, fit=(RightMat)] (RightOuter) {};
\node[below=4pt of RightOuter] {\small MAC-KKT conditions};
\node[labelbox, above=0.2pt of RightMat-1-1] {Stationarity};
\node[labelbox, above=0.2pt of RightMat-2-1] {Complementary Slackness};
\node[labelbox, above=0.2pt of RightMat-3-1] {Primal Feasibility};
\node[labelbox, above=0.2pt of RightMat-4-1] {Dual Feasibility};

\draw[arrow] ([yshift=8pt]LeftOuter.east) -- ([yshift=8pt]RightOuter.west);
\draw[arrow] ([yshift=-8pt]RightOuter.west) -- ([yshift=-8pt]LeftOuter.east);
\end{tikzpicture}
\caption{Symmetry between the KKT conditions for the BC and for the MAC.}
\label{fig:KKT equivalence}
\end{figure*}

\section{Layer-Wise Lagrangian Duality}
\label{sec:dual}

We present a duality relationship between the BC and MAC weighted sum-rate
maximization problems by analyzing the structures of their KKT conditions in each layer. 
Although the BC problem \eqref{BC:WSR prob} is nonconvex, the KKT conditions are still necessary at the optimum. For the MAC problem \eqref{MAC:WSR prob}, the KKT conditions are both necessary and sufficient. The two sets of KKT conditions can be analyzed layer-wise to reveal their structural similarity. 

\subsection{KKT Condition for BC}
For the BC problem \eqref{BC:WSR prob}, we introduce the following Lagrangian multipliers: 
\begin{itemize}
\item $\Phi_i\succeq0$ associated with $S_i\succeq0$, 
\item $\Delta_i\in\mathbb H^{N_i}$ associated with $D_{i} = I_{N_i} + \sum\nolimits_{m>i} G_iS_mG^\hh_i$, 
\item $\lambda \ge 0$ associated with $\sum\nolimits_{i}\operatorname{Tr}(S_i)\le 1$, 
\end{itemize}
with notation 
$\bm \Phi =\{\Phi_1,\cdots,\Phi_k \}$ and $\bm \Delta =\{\Delta_1,\cdots,\Delta_k\}$.
The stationarity condition with respect to $S_i$ is
\begin{equation}
\label{BC:KKT:stationarity:S}
\beta_iG^\hh_i(D_i + G_iS_iG^\hh_i)^{-1}G_i-\sum_{m<i}G^\hh_m\Delta_m G_m+\Phi_i = \lambda I_M.
\end{equation}
The stationarity condition with respect to $D_i$ is
\begin{equation}
\label{BC:KKT:stationarity:D}
\Delta_i = \beta_i\bigl(D^{-1}_i-(D_i + G_iS_iG^\hh_i)^{-1}\bigr).
\end{equation}
The complementary slackness conditions are
\begin{equation}
\label{BC:KKT:complementary:Phi}
\operatorname{Tr}(\Phi_iS_i)=0
\end{equation}
and
\begin{equation}
\label{BC:KKT:complementary:lambda}
\lambda\Biggl(\sum^k_{i=1}\operatorname{Tr}(S_i)-1\Biggr) = 0.
\end{equation}
It is worth noting that $\lambda>0$ holds at every KKT point, 
so that the power constraint is always met with equality.
To see this, we specialize the $S_i$-stationarity condition \eqref{BC:KKT:stationarity:S} to $i=1$ as $\beta_1G^\hh_1(I_{N_1} + G_1S_1G^\hh_1)^{-1}G_1+\Phi_1 = \lambda I_M$; since $I_{N_1} + G_1S_1G^\hh_1\succeq I_{N_1}$, $\lambda=0$ would force $G_1=0$, thus contradicting the assumption that each $G_i$ is nonzero. 

Further, since $\Phi_i\succeq0$ and $S_i\succeq0$, \eqref{BC:KKT:complementary:Phi} can be equivalently written as
\begin{equation}
    \Phi_iS_i = S_i\Phi_i=0.
\end{equation}

\subsection{KKT Condition for MAC}
For the MAC problem \eqref{MAC:WSR prob}, we introduce the following Lagrangian multipliers: 
\begin{itemize}
\item $\Psi_i\succeq0$ associated with $W_i\succeq0$, 
\item $\Gamma_i\in\mathbb H^{M}$ associated with ${E}_i = I_M + \sum\nolimits_{m< i}G^\hh_m W_m G_m$, 
\item $\mu \ge 0$ associated with $\sum\nolimits_{i}\operatorname{Tr}(W_i)\le 1$, 
\end{itemize}
with notation $\bm \Psi =\{\Psi_1,\cdots,\Psi_k \}$ and $\bm \Gamma =\{\Gamma_1,\cdots,\Gamma_k\}$.
The stationarity condition with respect to $W_i$ is
\begin{equation}
\label{MAC:KKT:stationarity:W}
\beta_iG_i({E}_i+G^\hh_iW_iG_i)^{-1}G^\hh_i-\sum_{m>i}G_i\Gamma_mG^\hh_i+\Psi_i = \mu I_{N_i}.
\end{equation}
The stationarity condition with respect to ${E}_i$ is
\begin{equation}
\label{MAC:KKT:stationarity:E}
\Gamma_i = \beta_i\Bigl({E}^{-1}_i-({E}_i + G^\hh_iW_iG_i)^{-1}\Bigr).
\end{equation}
The complementary slackness conditions are
\begin{equation}
\label{MAC:KKT:complementary:Psi}
\operatorname{Tr}\bigl(\Psi_iW_i\bigr) = 0
\end{equation}
and
\begin{equation}
\label{MAC:KKT:complementary:mu}
    \mu\Biggl(\sum^k_{i=1}\operatorname{Tr}(W_i) - 1\Biggr)=0.
\end{equation}
Again, we can show that $\mu >0$, i.e.,
the power constraint is always met with equality. 
Also, since $\Psi_i\succeq0$ and $W_i\succeq0$, \eqref{MAC:KKT:complementary:Psi} is equivalent to
\begin{equation}
    \Psi_iW_i = W_i\Psi_i = 0.
\end{equation}

\subsection{MAC-BC Duality}

We now establish the BC-MAC duality for weighted sum-rate maximization from a Lagrangian perspective. 
Specifically, we show that $\Delta_i$, the Lagrangian multiplier associated with the $D_i$-constraint in the BC problem \eqref{BC:WSR prob}, normalized by the dual variable $\lambda>0$ for the BC power constraint, induces the optimal input covariance $W_i$ in the MAC problem \eqref{MAC:WSR prob}. 

Similarly, $\Gamma_i$, the Lagrangian multiplier associated with the $E_i$-constraint in the MAC problem \eqref{MAC:WSR prob}, normalized by the dual variable $\mu>0$ for the MAC power constraint, induces the optimal input covariance $S_i$ in the BC problem \eqref{BC:WSR prob}. 

Moreover, the rate-tuples of the BC and the MAC are identical. Hence, the BC and MAC capacity regions are duals of each other.

\begin{theorem}
\label{thm:KKT}
Consider the BC weighted sum capacity in \eqref{BC:WSR prob} and the MAC weighted sum capacity in \eqref{MAC:WSR prob}. Given the KKT point  $(\bm S,\bm D,\bm \Phi,\bm \Delta,\lambda)$ of the BC problem, we can construct the KKT point $(\bm W,\bm E,\bm \Psi,\bm \Gamma,\mu)$ of the MAC problem as
\begin{equation}
\label{construction:BC to MAC}
\begin{aligned}
W_i &= \frac{\Delta_i}{\lambda},\quad \Gamma_i = \lambda S_i,\quad \mu=\lambda,\\
{E}_i &= I_M + \sum\nolimits_{m< i}G^\hh_m W_m G_m,\\
\Psi_i &= \lambda D_i - \beta_iG_i({E}_i + G^\hh_i W_i G_i)^{-1}G^\hh_i.
\end{aligned}
\end{equation}
Conversely, given the KKT point $(\bm W,\bm E,\bm \Psi,\bm\Gamma,\mu)$ of the MAC problem, we can construct the KKT point $(\bm S,\bm D,\bm\Phi,\bm\Delta,\lambda)$ of the BC problem as
\begin{equation}
\label{construction:MAC to BC}
\begin{aligned}
S_i &= \frac{\Gamma_i}{\mu},\quad \Delta_i = \mu W_i,\quad \lambda=\mu,\\
D_i &= I_{N_i} + \sum\nolimits_{m>i} G_iS_mG^\hh_i,\\ 
\Phi_i &= \mu{E}_i - \beta_iG^\hh_i(D_i + G_iS_iG^\hh_i)^{-1}G_i.
\end{aligned}
\end{equation}
Furthermore, the corresponding layer rates are identical,
i.e., $R_i=\widetilde R_i, \forall i$.
\end{theorem}

\section{Proof of Theorem~\ref{thm:KKT}}
\label{sec:proof}

Observe that the $S_i$-stationarity condition \eqref{BC:KKT:stationarity:S} and the $W_i$-stationarity condition \eqref{MAC:KKT:stationarity:W} have different summation indices. 
To make the proof easier, we rewrite the $S_i$-stationarity condition \eqref{BC:KKT:stationarity:S} by substituting in $W_i=\Delta_i/\lambda$ and the definition of ${E}_i$ in \eqref{def:E} as
\begin{equation}
\label{S-stationarity:1}
\beta_iG^\hh_i(D_i + G_iS_iG^\hh_i)^{-1}G_i = \lambda {E}_i - \Phi_i.
\end{equation}
Likewise, using $S_i=\Gamma_i/\mu$ and the definition of $D_i$ in \eqref{def:D}, we rewrite the $W_i$-stationarity condition \eqref{MAC:KKT:stationarity:W} as
\begin{equation}
\label{W-stationarity:1}
\beta_iG_i({E}_i+G^\hh_iW_iG_i)^{-1}G^\hh_i = \mu D_i-\Psi_i.
\end{equation}
Then, the BC-KKT conditions and the MAC-KKT conditions become symmetric, as summarized in Fig.~\ref{fig:KKT equivalence}. This symmetry simplifies the proof of Theorem~\ref{thm:KKT} significantly, because it is now sufficient to consider the BC-to-MAC direction only; the reverse direction can be readily verified by interchanging the BC variables and the MAC variables.

For the BC-to-MAC direction, assuming that the given tuple $(\bm S,\bm D,\bm\Phi,\bm\Delta,\lambda)$ already satisfies the BC-KKT conditions, we aim to show that the constructed $(\bm W,\bm{E},\bm\Psi,\bm\Gamma,\mu)$ in \eqref{construction:BC to MAC} satisfies the MAC-KKT conditions. First, we observe that $\Psi_i$ in \eqref{construction:BC to MAC} enforces the $W_i$-stationarity condition \eqref{W-stationarity:1} directly. Second, we establish the ${E}_i$-stationarity condition \eqref{MAC:KKT:stationarity:E} as
\begin{align}
&\beta_i\bigl({E}^{-1}_i-({E}_i + G^\hh_iW_iG_i)^{-1}\bigr)\notag\\
&\quad \overset{(a)}{=} \beta_i\bigl({E}^{-1}_i - ({E}_i + {E}_iS_iG^\hh_iD^{-1}_iG_i)^{-1}\bigr)\notag\\
&\quad \overset{}{=} \,\,\beta_i\bigl(I_{M}-(I_{M}+S_iG^\hh_iD^{-1}_iG_i)^{-1}\bigr){E}^{-1}_i\notag\\
&\quad \overset{(b)}{=} \beta_iS_iG^\hh_i(D_i+G_iS_iG_i^\hh)^{-1}G_i{E}^{-1}_i\notag\\
&\quad \overset{(c)}{=} S_i(\lambda {E}_i - \Phi_i){E}^{-1}_i\overset{(d)}{=} \lambda S_i = \Gamma_i.
\label{tilde D-stationary}
\end{align}
Step $(a)$ in \eqref{tilde D-stationary} follows from
\begin{align}
G^\hh_iW_iG_i &= \frac{1}{\lambda}G^\hh_i\Delta_iG_i\notag\\
&= \frac{\beta_i}{\lambda}G^\hh_i\bigl(D^{-1}_i-(D_i + G_iS_iG^\hh_i)^{-1}\bigr)G_i\notag\\
&= \frac{\beta_i}{\lambda}G^\hh_i(D_i + G_iS_iG^\hh_i)^{-1}G_iS_iG^\hh_iD_i^{-1}G_i\notag\\
&= \left({E}_i-\frac{1}{\lambda}\Phi_i\right)S_iG^\hh_iD_i^{-1}G_i\notag\\
&= {E}_iS_iG^\hh_iD_i^{-1}G_i,
\label{equal rate:1}
\end{align}
where the first line uses $W_i=\Delta_i/\lambda$, the second line uses the $D_i$-stationarity condition \eqref{BC:KKT:stationarity:D}, the third line uses the identity $A^{-1}-B^{-1}=B^{-1}(B-A)A^{-1}$, the fourth line uses the $S_i$-stationarity condition \eqref{S-stationarity:1},
and the last line uses $\Phi_iS_i=0$. 

Moreover, step $(b)$ in \eqref{tilde D-stationary} uses the identity $I-(I+AC^{-1}B)^{-1} = A(C+BA)^{-1}B$. Step $(c)$ uses the $S_i$-stationarity condition \eqref{S-stationarity:1},
and step $(d)$ uses $S_i\Phi_i=0$.

Next, we show that $W_i=\Delta_i/\lambda$ is primal feasible for the MAC problem. Since $\Delta_i\succeq0$ and $\lambda > 0$, we have $W_i\succeq0$. To show that $W_i$ satisfies the total power constraint, we combine $W_i=\Delta_i/\lambda$ and the $D_i$-stationarity condition \eqref{BC:KKT:stationarity:D} to arrive at 
\begin{align}
W_i &= \frac{\beta_i}{\lambda}\bigl(D^{-1}_i-(D_i + G_iS_iG^\hh_i)^{-1}\bigr)\notag\\
&= \frac{\beta_i}{\lambda}(D_i + G_iS_iG^\hh_i)^{-1}G_iS_iG^\hh_i D^{-1}_i,
\label{W=S:1}
\end{align}
where the second line uses $A^{-1}-B^{-1}=B^{-1}(B-A)A^{-1}$. 
To simplify further, 
we post-multiply both sides of \eqref{W=S:1} by $D_i$, and then take traces with cyclic shifts to get
\begin{align}
\operatorname{Tr}(D_iW_i) &= \frac{\beta_i}{\lambda}\operatorname{Tr}\bigl(G^\hh_i(D_i + G_iS_iG^\hh_i)^{-1}G_iS_i\bigr)\notag\\
&= \frac{1}{\lambda}\operatorname{Tr}\bigl((\lambda{E}_i-\Phi_i)S_i\bigr)= \operatorname{Tr}({E}_iS_i),
\label{W=S:2}
\end{align}
where the second line uses the $S_i$-stationarity condition 
\eqref{S-stationarity:1}
and $\Phi_iS_i=0$. With the definitions of $D_i$ and ${E}_i$ in \eqref{def:D} and \eqref{def:E} plugged in, \eqref{W=S:2} becomes
\begin{multline}
\operatorname{Tr}(W_i)-\operatorname{Tr}(S_i)=\\
\sum_{m<i}\operatorname{Tr}(G^\hh_mW_mG_mS_i) - \sum_{m>i}\operatorname{Tr}(G_iS_mG^\hh_iW_i).
\label{W=S:3}
\end{multline}
Summing both sides of \eqref{W=S:3} over $i$ gives
\begin{align}
&\sum\nolimits_i\operatorname{Tr}(W_i)=\sum\nolimits_i\operatorname{Tr}(S_i)\le1,
\label{W=S:4}
\end{align}
because the double-sum terms, $\sum_i\sum_{m<i}\operatorname{Tr}(G^\hh_mW_mG_mS_i)$ and $\sum_i\sum_{m>i}\operatorname{Tr}(G_iS_mG^\hh_iW_i)$, are identical. 

Furthermore, because the weighted sum capacity is strictly increasing with the total power, we must have $\sum_i\operatorname{Tr}(S_i)=1$ at any KKT point of the BC problem, and then the MAC complementary slackness $\lambda(\sum_{i=1}^k \mathrm{Tr}(W_i)-1)=0$ readily follows from \eqref{W=S:4}.

It remains to prove the KKT conditions related to $\Psi_i$.
By the assumption $\Phi_i\succeq0$, the $S_i$-stationarity condition \eqref{S-stationarity:1} implies
\begin{equation}
\label{Schur:1}
 \lambda {E}_i - \beta_iG^\hh_i(D_i + G_iS_iG^\hh_i)^{-1}G_i\succeq0.
\end{equation}
By the Schur complement linear matrix inequality (LMI) \cite{Fuzhen_book}, we can show that \eqref{Schur:1} is equivalent to
\begin{equation}
\label{Schur:2}
\lambda D_i + \lambda G_iS_iG^\hh_i - \beta_iG_i{E}^{-1}_iG^\hh_i\succeq0.
\end{equation}
Applying $\lambda S_i = \beta_i({E}^{-1}_i - ({E}_i + G^\hh_iW_iG_i)^{-1})$ from \eqref{tilde D-stationary}, we further rewrite \eqref{Schur:2} as
\begin{equation}
\label{Schur:3}
\lambda D_i - \beta_iG_i({E}_i + G^\hh_iW_iG_i)^{-1}G^\hh_i\succeq0,
\end{equation}
which gives the dual feasibility $\Psi_i\succeq0$. Moreover, we verify the complementary-slackness condition
\begin{align}
&\operatorname{Tr}(\Psi_iW_i)\notag\\ 
&=\operatorname{Tr}(\lambda D_iW_i) - \beta_i\operatorname{Tr}\left(({E}_i+ G^\hh_iW_iG_i)^{-1}G^\hh_iW_iG_i\right)\notag\\
&=\operatorname{Tr}(\lambda D_iW_i) - \beta_i\operatorname{Tr}\left(I_{M}-({E}_i+G^\hh_iW_iG_i)^{-1}{E}_i\right)\notag\\
&=\operatorname{Tr}(\lambda D_iW_i) - \beta_i\operatorname{Tr}\left(\left({E}_i^{-1}-({E}_i+G^\hh_iW_iG_i)^{-1}\right){E}_i\right)\notag\\
&=\operatorname{Tr}(\lambda D_iW_i) - \operatorname{Tr}(\lambda S_i{E}_i)=0,
\label{Psi W}
\end{align}
where the third line uses $A^{-1}B = I-A^{-1}(A-B)$, the second last line uses \eqref{tilde D-stationary}, and the last line uses \eqref{W=S:2}. Thus far, all the MAC-KKT conditions have been established.

Finally, it follows from \eqref{equal rate:1} that
\begin{equation}
{E}^{-1}_iG^\hh_iW_iG_i = S_iG^\hh_iD^{-1}_iG_i,
\label{equal rate:2}
\end{equation}
which, by Sylvester's determinant identity, gives
\begin{equation}
\log\bigl|I_M+G^\hh_iW_iG_i{E}_i^{-1}\bigr|
=
\log\bigl|I_{N_i}+G_iS_iG^\hh_iD_i^{-1}\bigr|.
\label{equal rate:3}
\end{equation}
Hence, the rate equality $R_i=\widetilde{R}_i$ holds.

\section{KKT Inverse-Difference Transform}
\label{sec:transform}

BC-MAC duality allows us to solve the nonconvex BC covariance optimization via its reciprocal MAC counterpart. The MAC problem is a convex optimization problem and can therefore be solved efficiently by the standard methods. Once an optimal MAC covariance tuple is obtained, the classical approach is to transform the MAC covariance matrices to the BC covariance matrices using the covariance transformation of \cite{Vishwanath2003}.
In this section, we develop a more direct method to recover the BC covariance from the MAC covariance based on the layered KKT correspondence in the previous section. 


Let us briefly review the covariance transformation \cite{Vishwanath2003}. With each channel matrix $G_i$ doubly whitened as
\begin{equation}
F_i
=
{D}_i^{-\frac{1}{2}}G_iE_i^{-\frac{1}{2}}
\in\mathbb C^{N_i\times M},
	\label{eq:classical_transform_1}
\end{equation}
the BC and MAC rate expressions can be rewritten as
\begin{equation}
R_i = \log\bigl|I_{N_i}+F_i(E^{\frac{1}{2}}_iS_iE^{\frac{1}{2}}_i)F_i^\hh\bigr|
\end{equation}
and
\begin{equation}
\widetilde R_i = \log\bigl|I_{M}+F_i^\hh(D^{\frac{1}{2}}_iW_iD^{\frac{1}{2}}_i)F_i\bigr|.
\end{equation}
Furthermore, let
\begin{equation}
F_i=U_i\Sigma_iV_i^{\hh}
\end{equation}
be the SVD of the doubly whitened channel,
where
$U_i\in\mathbb C^{N_i\times r_i}$ and
$V_i\in\mathbb C^{M\times r_i}$ with $r_i=\operatorname{rank}(F_i)$. Then $U_i$ and $V_i$ can be used to define a mapping
\begin{equation}
\mathcal{T}_{i}(A)= V_iU_i^{\hh}AU_iV_i^{\hh},
\label{eq:mapping}
\end{equation}
which transforms an $N_i\times N_i$ covariance matrix $A$ to an $M\times M$ covariance matrix $\mathcal{T}_{i}(A)$, while preserving the log-determinant 
\begin{equation}
\log|I_M+F^\hh_iAF_i|
=
\log|I_{N_i}
+F_i\mathcal{T}_{i}(A)F_i^\hh|.
\end{equation}
Applying this mapping to the whitened MAC covariance
\begin{equation}
D_i^{\frac{1}{2}}W_iD_i^{\frac{1}{2}}
\end{equation}
gives the whitened BC covariance
\begin{equation}
\mathcal{T}_{i}(D_i^{\frac{1}{2}}W_iD_i^{\frac{1}{2}})
=
V_iU_i^{\hh}D_i^{\frac{1}{2}}W_iD_i^{\frac{1}{2}}U_iV_i^{\hh},
\end{equation}
from which the corresponding BC covariance is recovered as
\begin{equation}
S_i = {E}_i^{-\frac{1}{2}}\mathcal{T}_{i}(D_i^{\frac{1}{2}}W_iD_i^{\frac{1}{2}}){E}_i^{-\frac{1}{2}}.
	\label{eq:classical_transform_2}
\end{equation}

The rationale behind the mapping \eqref{eq:mapping} and the proof of why this 
works for the MAC-BC covariance transform are not straightforward.
We now propose a more principled approach to recover $\bm S$ from $\bm W$ using
Lagrangian duality theory. We assume that $\bm W$ is an optimal MAC covariance, 
so that the MAC-KKT conditions are satisfied. In the MAC-to-BC direction, combining \eqref{MAC:KKT:stationarity:E} and \eqref{construction:MAC to BC} yields
\begin{equation}
S_i = \frac{\beta_i}{\mu}\Bigl({E}^{-1}_i-({E}_i + G^\hh_iW_i G_i)^{-1}\Bigr).
\label{S_i sol}
\end{equation}
Since $E_i + G_i^H W_i G_i = E_{i+1}$, \eqref{S_i sol} can be written more succinctly as
\begin{equation}
\label{S_i sol new}
S_i = \frac{\beta_i}{\mu}\Bigl({E}^{-1}_i - {E}_{i+1}^{-1}\Bigr).
\end{equation}
Each $E_i$ is determined by $\bm W$, and the multiplier $\mu$ is chosen to normalize the total power, i.e., $\sum_i\operatorname{Tr}(S_i)=1$. These are much simpler steps than the classical transform (\ref{eq:classical_transform_1})-(\ref{eq:classical_transform_2}). We call this new transform the \emph{KKT inverse-difference transform}. 

The reason that the KKT inverse-difference transform is much simpler is that it takes advantage 
of the KKT conditions associated with the optimal MAC and BC covariance matrices. 
In contrast to the classical transform between arbitrary achievable MAC and BC rate-tuple pairs, 
by focusing on the rate-tuples on the boundary of the capacity regions, which are the solution 
to the respective weighted sum-rate maximization problems, we are able to arrive at a much simpler 
transform.

Furthermore, we show that the matrix inversions in \eqref{S_i sol new} can be simplified. Let $d_i=\operatorname{rank}(W_i)$ and take the matrix factorization
\begin{equation}
\label{low-rank factorization}
W_i=L_iL_i^{\hh},
\quad\text{where}\;\;
L_i\in\mathbb C^{N_i\times d_i}.
\end{equation}
With the definition
\begin{equation}
P_i=G_i^{\hh}L_i\in\mathbb C^{M\times d_i},
\end{equation}
the recursion $E_{i+1} = E_i + G^\hh_i W_iG_i$ can be rewritten as
\begin{equation}
\label{E recursion}
{E}_{i+1}
=
{E}_i+P_iP_i^{\hh}.
\end{equation}
Applying the Woodbury identity to \eqref{E recursion} then yields
\begin{equation}
{E}_{i+1}^{-1}
=
{E}_i^{-1} - {E}_i^{-1}P_i
\left(I_{d_i}+P_i^{\hh}E_i^{-1}P_i\right)^{-1}
P_i^\hh{E}_i^{-1}.
\label{Woodbury simplification}
\end{equation}
Thus, the KKT inverse-difference transform in \eqref{S_i sol new} reduces to
\begin{equation}
\label{S_i sol simplified}
S_i = \frac{\beta_i}{\mu}\Bigl({E}_i^{-1}P_i
\left(I_{d_i}+P_i^{\hh}E_i^{-1}P_i\right)^{-1}
P_i^\hh{E}_i^{-1}\Bigr),
\end{equation}
where the only matrix inversion is that of the $d_i\times d_i$ matrix $I_{d_i}+P_i^{\hh}E_i^{-1}P_i$. Then, $E^{-1}_i$ can be obtained recursively. 

We note that \eqref{S_i sol simplified} is computationally much more efficient than \eqref{S_i sol new} when $N_i\ll M$. In this regime, although the factorization in \eqref{low-rank factorization} incurs a one-time cost of $O(N^3_i)$ per user, the matrix-inversion complexity is significantly reduced from $O(M^3)$ to $O(d^3_i)$, where $d_i\le N_i$. 

The KKT inverse-difference transform is summarized in Algorithm \ref{alg:KKT inverse-difference}.

\begin{algorithm}[t]
\caption{KKT Inverse-Difference Transform}
\label{alg:KKT inverse-difference}
\begin{algorithmic}[1]
\STATE $E_1 \gets I_M$ 
\FOR{$i=1,\ldots,k$} 
\STATE $E_{i+1} \gets E_i + G^\hh_iW_iG_i$
\STATE $S_i \gets \beta_i\left({E}_i^{-1}- E_{i+1}^{-1}\right)$ with either direct computation or via low-rank factorization \eqref{low-rank factorization}-\eqref{S_i sol simplified}. 
\ENDFOR 
\STATE $\mu \gets \sum_{i}\operatorname{Tr}(S_i)$ 
\STATE $S_i \gets S_i/\mu, \forall i=1,\ldots,k$
\end{algorithmic}
\end{algorithm}

\section{Connection to Minimax Duality}
\label{sec:Sato}

The earlier work \cite{Yu2006} gives a Lagrangian interpretation of the BC-MAC duality for the special case of sum capacity based on a minimax optimization framework. Although this interpretation does not extend to the weighted-sum-capacity case, it is nevertheless instructive to explore its connection to the layer-wise Lagrangian duality developed in this paper. 

We first briefly review the sum-capacity Lagrangian duality interpretation in \cite{Yu2006}. Define the stacked channel matrix
\begin{equation}
H=
\begin{bmatrix}
    G_1\\
    \vdots\\
    G_k
\end{bmatrix}
\in\mathbb C^{N\times M},
\label{stacked_channel}
\end{equation}
where $N=\sum_{i} N_i$, and the aggregate BC input covariance matrix
\begin{equation}
\label{aggregate S}
S_\Sigma = \sum^k_{i=1}S_i\in\mathbb H^M_+.
\end{equation}
A key result for the Gaussian vector BC is that its sum capacity has the following characterization:
\begin{equation}
\begin{aligned}
    \min_{\Omega\succeq0}\ \max_{S_\Sigma\succeq0}\quad
    &\lim_{\epsilon\downarrow 0}
    \log\left|
        I_N+HS_\Sigma H^{\hh}(\Omega+\epsilon I_N)^{-1}
    \right|\\
    \text{\ \ subject to}\quad
    &\operatorname{Tr}(S_\Sigma)\leq 1\\
    &\,\mathcal P_{\rm blk}(\Omega)=I_{N},
\end{aligned}
\label{lfn_minimax}
\end{equation}
where the projection operator $\mathcal P_{\rm blk}(\Omega)$ extracts the block-diagonal part of $\Omega$ according to the dimensions $N_1,\ldots,N_k$. 

Here, the optimal $\Omega$ is the covariance matrix of an artificially correlated Gaussian noise vector $(Z_1^\T,\ldots,Z_k^\T)^\T\in\mathbb C^N$
across the receivers called the \emph{least-favorable noise} \cite{Yu2006}. The constraint $\mathcal P_{\rm blk}(\Omega)=I_{N}$ states that the artificial noise vector may be arbitrarily correlated across the receivers, while their marginals at each receiver must have fixed covariance matrices $\mathbb E[Z_iZ^\hh_i]=I_{N_i}$. The minimax formulation \eqref{lfn_minimax} follows from Sato's outer bound for the BC \cite{Sato1978}, i.e., for fixed $\Omega$, the mutual information objective (corresponding to allowing the receivers to cooperate) is an upper bound on the BC sum capacity. It turns out that after minimizing over all such noise covariance matrices $\Omega$, the cooperative upper bound can be shown to be achievable for sum rate \cite{YuCioffi2004}. This justifies the minimax formulation \eqref{lfn_minimax} of the BC sum capacity. The limit $\epsilon\downarrow0$ in the objective allows for the possible singularity of $\Omega$. 

Under a set of simplifying assumptions: (i) $M=N$; (ii) the stacked channel $H$ is nonsingular; (iii) the optimal $\Omega$ is nonsingular; (iv) the optimal $S_\Sigma$ is nonsingular,
the stationarity conditions of the minimax problem \eqref{lfn_minimax} can be written as 
\begin{align}
H^\hh (HS_\Sigma H^\hh+\Omega)^{-1}H&= \lambda' I_M,
    \label{direct_kkt_S}\\
\Omega^{-1}-(HS_\Sigma H^\hh+\Omega)^{-1}&=\Delta',
    \label{direct_kkt_D}
\end{align}
where $\lambda' \ge 0$ is the Lagrangian multiplier associated with the constraint $\operatorname{Tr}(S_\Sigma)\leq 1$, 
and $\Delta'\in\mathbb H^N$ is the block-diagonal
Lagrangian multiplier associated with the constraint $\mathcal P_{\rm blk}(\Omega)=I_N$ so that $\Delta'=\mathcal{P}_{\rm blk}(\Delta')$. By simple algebraic manipulation as shown in \cite{Yu2006}, \eqref{direct_kkt_S} and \eqref{direct_kkt_D} can be solved explicitly for the primal variables $(S_\Sigma,\Omega)$ as
\begin{align}
S_\Sigma &= \frac{1}{\lambda'}I_M - \left(H^\hh\Delta' H+\lambda' I_M \right)^{-1},
    \label{direct_S_solution}\\
\Omega &= H\left(H^\hh\Delta' H+ \textstyle  \lambda' I_M \right)^{-1}H^\hh.
    \label{direct_D_solution}
\end{align}
Substituting \eqref{direct_S_solution} and \eqref{direct_D_solution} into the objective of \eqref{lfn_minimax} gives
\begin{equation}
\log\left|I_M+S_\Sigma H^\hh \Omega^{-1}H\right|
    = 
\log\left|I_M + \frac{1}{\lambda'}H^\hh\Delta' H \right|.
    \label{direct_kkt_logdet_identity}
\end{equation}
The right-hand side above can be recognized as the sum-capacity expression of the reciprocal MAC with 
\begin{equation} 
\frac{\Delta'}{\lambda'}=\operatorname{blkdiag}(W_1,\ldots,W_k) \label{dual_W_delta},
\end{equation}
from which the BC-MAC duality emerges naturally. We note that the simplifying assumptions (i)-(iv) can be removed via a series of channel-reduction steps \cite{Yu2006}. For ease of discussion, we assume (i)-(iv) in the rest of this section.

The key observation here is that the Lagrangian-multiplier-to-input-covariance relation \eqref{dual_W_delta} of \cite{Yu2006} is analogous to the construction $W_i = {\Delta_i}/{\lambda}$ in \eqref{construction:BC to MAC} of this paper, \emph{although the dual variables are with respect to completely different constraints in the two settings}. More specifically, when $\lambda=\lambda'$, $\Delta_i$ coincides with the $i$-th diagonal block of $\Delta'$, i.e.,
\begin{equation}
[\Delta']_{ii} = \Delta_i,\quad\forall i=1,\ldots,k.
\label{eq:delta_identity}
\end{equation}

The reason that the two different duality formulations give essentially 
the same input covariance in the dual MAC is that both Lagrangian dual formulations 
are with respect to some constraints on the noises in the BC. 
Now, since the Lagrangian dual variables have the interpretation of being the
sensitivity of the objective function with respect to a relaxation of the
constraints, we can formalize the identity \eqref{eq:delta_identity} via a
sensitivity argument. Toward this end, let 
\begin{equation}
  \Theta_i  = \mathbb E[Z_iZ^\hh_i]\succ0
\end{equation}
be a variable marginal noise covariance, so that the BC sum capacity can be written as a function $C(\Theta_1,\ldots,\Theta_k)$. By the least-favorable-noise formulation \cite{Yu2006}, 
\begin{equation}
\label{sum capacity:minimax}
C(I_{N_1},\ldots,I_{N_k}) = f(S^\star_\Sigma,\Omega^\star),
\end{equation}
where
\begin{equation}
f(S_\Sigma,\Omega) = \log\left|I_N+HS_\Sigma H^{\hh}\Omega^{-1}\right|,
\end{equation}
and $(S^\star_\Sigma,\Omega^\star)$ is a saddle point of the minimax problem \eqref{lfn_minimax}. Now suppose we apply a Hermitian perturbation $\delta\Pi_0$ to $\Theta_i$, where $\Pi_0\in\mathbb H^{N_i}$ and $\delta>0$. Because $[\Omega]_{ii}=\Theta_i$, the following two perturbations are equivalent:
\begin{equation}
\Theta_i + \delta\Pi_0 \; \Leftrightarrow \; \Omega + \delta\Pi_1,
\end{equation} 
where
\begin{equation}
\Pi_1 = \operatorname{blkdiag}(0,\ldots,0,\Pi_0,0,\ldots,0)\in\mathbb H^{N}.
\end{equation}
Thus, the sensitivity of $C$ with respect to the perturbation $\delta\Pi_0$ can be evaluated as
\begin{align}
&\frac{\partial}{\partial \delta}C(I_{N_1},\ldots,I_{N_i}+\delta\Pi_0,\ldots,I_{N_k})\Big|_{\delta=0}\notag\\
&\quad = \operatorname{Tr}\Biggl(\frac{\partial f}{\partial \Omega}\bigg|_{(S_\Sigma,\Omega)=(S^\star_\Sigma,\Omega^\star)}\Pi_1\Biggr)\notag\\
&\quad = \operatorname{Tr}\bigl(\bigl[(\Omega^\star+HS^\star_\Sigma H^\hh)^{-1} - (\Omega^\star)^{-1}\bigr]\Pi_1\bigr)\notag\\
&\quad = \operatorname{Tr}\bigl(-\Delta'\Pi_1\bigr)= \operatorname{Tr}\bigl([-\Delta']_{ii}\Pi_0\bigr),
\label{mimus Delta:minimax}
\end{align}
where the last line uses the KKT condition \eqref{direct_kkt_D}.

On the other hand, by setting weights $\beta_i$ to one in \eqref{BC:WSR prob}, the weighted-sum-capacity problem can be reduced to the sum-capacity problem. This yields an alternative sum-capacity expression
\begin{equation}
\label{sum capacity:minimax}
C(I_{N_1},\ldots,I_{N_k}) = g(\bm S^\star,\bm D^\star),
\end{equation}
where
\begin{equation}
\label{sum capacity:layered}
g(\bm S,\bm D) = \sum\nolimits_{j}\bigl(\log\bigl|D_j + G_jS_jG^\hh_j\bigr| - \log\bigl|D_j\bigr|\bigr),
\end{equation}
and $(\bm S^\star,\bm D^\star)$ is the optimal solution to \eqref{BC:WSR prob} with each $\beta_i=1$. Since perturbing $\Theta_i$ by $\delta\Pi_0$ alters $D_i$ by the same amount while leaving all other $D_j$ unchanged, i.e.,
\begin{equation}
\Theta_i + \delta\Pi_0 \; \Leftrightarrow \; D_i + \delta\Pi_0,
\end{equation} 
the sensitivity of $C$ to this perturbation can be evaluated as
\begin{align}
&\frac{\partial}{\partial\delta}C(I_{N_1},\ldots,I_{N_i}+\delta\Pi_0,\ldots,I_{N_k})\Big|_{\delta=0}\notag\\
&\quad= \operatorname{Tr}\Biggl(\frac{\partial g}{\partial D_i}\bigg|_{(\bm S,\bm D)=(\bm S^\star,\bm D^\star)}\Pi_0\Biggr)\notag\\
&\quad= \operatorname{Tr}\bigl(\bigl[(D^\star_i+G_iS^\star_iG^\hh_i)^{-1} - (D^\star_i)^{-1}\bigr]\Pi_0\bigr)\notag\\
&\quad= \operatorname{Tr}\bigl(-\Delta_i\Pi_0\bigr),
\label{mimus Delta:layered}
\end{align}
where the last line uses the $D_i$-stationarity condition \eqref{BC:KKT:stationarity:D} with $\beta_i=1$. Because $\Pi_0$ is arbitrary, comparing \eqref{mimus Delta:minimax} and \eqref{mimus Delta:layered} establishes $[\Delta']_{ii}=\Delta_i$.

This connection also explains why algebraically the variable $D_i$ needs to 
be introduced in the BC problem \eqref{BC:WSR prob} in order
to establish duality. The effective noise $D_i$ in the layer-wise Lagrangian 
interpretation framework is in essence the per-layer counterpart of $\Omega$ in
the sum-capacity minimax duality framework.
If we had substituted $D_i=I_{N_i} + \sum_{m>i} G_iS_mG^\hh_i$ into the objective 
function of \eqref{BC:WSR prob}, it would reduce to a function of $\bm S$ alone, 
with the marginal noise covariance frozen at $I_{N_i}$. Then, the noise 
perturbation driving the sensitivity argument would no longer enter the BC problem. 


\section{Generalized Linear Constraints}
\label{sec:extension}

We now extend the layer-wise Lagrangian duality to a BC with a set of $J$ linear constraints on the BC input covariance:
\begin{equation}
\label{general linear constraints}
\sum^k_{i=1}\operatorname{Tr}(S_iQ_j)\le 1,\quad \forall j=1,\ldots,J,
\end{equation}
where each constraint matrix $Q_j\succeq0$. Several commonly used power constraints are special cases of
\eqref{general linear constraints}: 
\begin{enumerate} 
\item If $J=1$ and
$Q_1=I_M$, then
\eqref{general linear constraints} reduces to the total power constraint; 
\item If $J=M$ and $Q_j=e_je_j^{\hh}$, then \eqref{general linear constraints} becomes the per-antenna power constraint
\begin{equation}
\sum\nolimits_{i}\operatorname{Tr}(S_i)_{jj}\leq 1,
    \qquad \forall j=1,\ldots,M;
\end{equation}
\item With $\mathcal G_j$ denoting the $j$-th group of transmit antennas, if
\begin{equation}
    Q_j=\sum_{r\in\mathcal G_j}e_re_r^\hh,
\end{equation}
then \eqref{general linear constraints} becomes the group-antenna power constraint
\begin{equation}
    \sum_{r\in\mathcal G_j}\sum^k_{i=1}\operatorname{Tr}(S_i)_{rr}\leq 1,
    \quad \forall j=1,\ldots,J.
\end{equation}
\end{enumerate}
Although $Q_j$ is diagonal in all three examples above, in a more general setting, $Q_j$ may contain nonzero off-diagonal entries that capture the antenna mutual coupling.

\subsection{BC Problem Relaxation and Its Reciprocal MAC}
\label{subsec:extended KKT}

For the convenience of the subsequent proof, we regularize each constraint matrix as
\begin{equation}
\label{regularization}
    Q_{j,\epsilon} = Q_{j} + \epsilon I_M\succ0,
\end{equation}
where $\epsilon>0$. The BC weighted-sum-capacity problem under the regularized linear constraints is
\begin{equation}
\label{BC:WSR prob:general}
\begin{aligned}
\underset{\bm S,\, \bm D}{\text{maximize}} &\quad \sum\nolimits_{i}\beta_i\Bigl(\log\bigl|D_i + G_iS_iG^\hh_i\bigr| - \log\bigl|D_i\bigr|\Bigr)\\
\text{subject to} 
  &\quad\,S_i\succeq 0,\quad \forall i\\
  &\quad\,D_{i} = I_{N_i} + \sum_{m>i} G_iS_mG^\hh_i,\quad \forall i\\
&\quad\,\sum\nolimits_i\operatorname{Tr}(S_iQ_{j,\epsilon})\le 1,\quad \forall j.
\end{aligned}
\end{equation}
Next, we consider a convex combination of the regularized constraint matrices:
\begin{equation}
\label{convex combine constraint}
Q_{\epsilon}(\bm v) = \sum^J_{j=1} {v}_jQ_{j,\epsilon},
\end{equation}
where $\bm{v}=({v}_1,\ldots,{v}_J)$ satisfies $\sum_jv_j=1$ and $v_j\ge0$ for each $j$. If all the $J$ constraints $\sum_i\operatorname{Tr}(S_iQ_{j,\epsilon})\le 1$ are satisfied, then $\sum_i\operatorname{Tr}(S_iQ_\epsilon(\bm{v}))\le1$ holds given any $\bm{v}$ on the simplex. Thus, the following problem
\begin{equation}
\label{BC:WSR prob:general:agg}
\begin{aligned}
\min_{\bm {v}}\max_{\bm S, \bm D} &\quad \sum\nolimits_{i}\beta_i\Bigl(\log\bigl|D_i + G_iS_iG^\hh_i\bigr| - \log\bigl|D_i\bigr|\Bigr)\\
\text{subject to} 
  &\quad\,S_i\succeq 0,\quad \forall i\\
  &\quad\,D_{i} = I_{N_i} + \sum_{m>i} G_iS_mG^\hh_i,\quad \forall i\\
&\quad\,\sum\nolimits_i\operatorname{Tr}\bigl(S_iQ_{\epsilon}(\bm{v})\bigr)\le 1\\
&\quad\,\sum\nolimits_jv_j=1,\quad v_j\ge0,\quad \forall j
\end{aligned}
\end{equation}
is a relaxation of \eqref{BC:WSR prob:general} in the sense that the optimal objective value of \eqref{BC:WSR prob:general:agg} upper-bounds that of \eqref{BC:WSR prob:general}. 
In the next subsection, we show that the upper bound is tight.

The Lagrangian multipliers in the development of Section~\ref{sec:dual} carry over to problem \eqref{BC:WSR prob:general:agg}, namely $\Phi_i\succeq0$ for the constraint $S_i\succeq0$, $\Delta_i\in\mathbb H^{N_i}$ for the constraint $D_{i} = I_{N_i} + \sum_{m>i} G_iS_mG^\hh_i$, and $\lambda\ge0$ for the constraint $\operatorname{Tr}(Q_\epsilon S)\le 1$. We further introduce two new Lagrangian multipliers: $\xi\in\mathbb R$ for the constraint $\sum_jv_j=1$, and $\rho\ge0$ for the constraint $v_j\ge0$. The $S_i$-stationarity condition now becomes
\begin{multline}
\label{BC:KKT:stationarity:S:general}
\beta_iG^\hh_i(D_i + G_iS_iG^\hh_i)^{-1}G_i-\sum_{m<i}G^\hh_m\Delta_m G_m+\Phi_i\\
=\lambda Q_{\epsilon}(\bm{v}).
\end{multline}
Compared with the total-power-constrained case in \eqref{BC:KKT:stationarity:S}, the only change is 
the replacement of $I_M$ by $Q_{\epsilon}(\bm{v})$ on the right-hand side. 

When the outer variable $\bm v$ is fixed, the proof of Theorem \ref{thm:KKT} in Section \ref{sec:proof} can now be carried over to the inner problem of \eqref{BC:WSR prob:general:agg} with the MAC noise covariance $I_M$ replaced by $Q_\epsilon(\bm v)$. In other words, \eqref{BC:WSR prob:general:agg} can be recast into the following minimax reciprocal MAC problem:
\begin{equation}
\label{MAC:WSR prob:general}
\begin{aligned}
\min_{\bm v}\max_{\bm W,\bm {E}}&\quad \sum\nolimits_{i}\beta_i\Bigl(\log\bigl|{E}_i + G^\hh_i W_i G_i\bigr| - \log\bigl|{E}_{i}\bigr|\Bigr)\\
  \text{subject to} 
  &\quad\,W_i\succeq 0,\quad\forall i\\
  &\quad\,{E}_i = Q_{\epsilon}(\bm v) + \sum_{m< i}G^\hh_m W_m G_m,\quad\forall i\\
  &\quad\sum\nolimits_{i}\operatorname{Tr}(W_i)\le 1\\
  &\quad\sum\nolimits_jv_j=1\\
  &\quad\, v_j\ge0,\quad \forall j.
\end{aligned}
\end{equation}
Note that this formulation makes the purpose of the constraint matrix regularization \eqref{regularization} explicit. Without it, the noise covariance $Q_\epsilon(\bm v)$ may be singular, and the effective noise covariance matrices $E_i$ may become noninvertible. 

We now state the main duality result for BC with generalized linear constraints as below. 

\begin{theorem}
The capacity region of the BC with generalized input constraints 
\eqref{general linear constraints} can be characterized by the 
optimization problem \eqref{BC:WSR prob:general:agg}, 
in the limit of $\epsilon \to 0$, assuming that the limit exists.
The BC in \eqref{BC:WSR prob:general:agg} and the MAC
in \eqref{MAC:WSR prob:general} are duals in the sense that
the inner problems of \eqref{BC:WSR prob:general:agg} and 
\eqref{MAC:WSR prob:general} have the same optimal value. 
The optimal solutions of the two problems are related by the 
KKT inverse-difference transform in Algorithm \ref{alg:KKT inverse-difference},
but with the MAC noise covariance $I_M$ replaced by $Q_\epsilon(\bm v)$. 
\end{theorem}

The development leading to the theorem statement already contains the main ingredients of the proof.
To complete the proof of the theorem, it remains to check that the relaxation of the BC formulation \eqref{BC:WSR prob:general:agg} is tight, which is a standard argument in convex analysis included below for completeness, and further, to argue that duality holds in the limit of $\epsilon \to 0$.

\subsection{Tightness of BC Problem Relaxation}

\label{subsec:inverse difference general}

For any $\bm v$ on the simplex, the constraint $\sum_i\operatorname{Tr}(S_iQ_\epsilon(\bm v))\le1$ of \eqref{BC:WSR prob:general:agg} is implied by the $J$ constraints of \eqref{BC:WSR prob:general}, so the feasible set of \eqref{BC:WSR prob:general:agg} contains that of \eqref{BC:WSR prob:general}. Hence, to show that the optimal solution $\bm S$ of \eqref{BC:WSR prob:general:agg} is also optimal for \eqref{BC:WSR prob:general}, it is sufficient to show that $\bm S$ is feasible for \eqref{BC:WSR prob:general}.


We solve the inner problem in \eqref{BC:WSR prob:general:agg} based on the solution of its dual MAC
\eqref{MAC:WSR prob:general}. 
The $v_j$-stationarity condition of \eqref{MAC:WSR prob:general} is
\begin{align}
\label{stationarity:v}
\sum\nolimits_i\operatorname{Tr}(\Gamma_iQ_{j,\epsilon})+\rho_j=\xi,
\end{align}
where $\Gamma_i\in\mathbb H^{M}$ is the Lagrangian multiplier associated with ${E}_i = Q_{\epsilon}(\bm v) + \sum\nolimits_{m< i}G^\hh_m W_m G_m$. Using the $E_i$-stationarity condition \eqref{MAC:KKT:stationarity:E} and the recursion $E_{i+1}=E_i+G^\hh_iW_iG_i$, \eqref{stationarity:v} can be rewritten as
\begin{align}
\label{v-stationarity:1}
\sum\nolimits_i\beta_i\bigl(\operatorname{Tr}({E}^{-1}_{i}Q_{j,\epsilon})-\operatorname{Tr}({E}^{-1}_{i+1}Q_{j,\epsilon})\bigr)+\rho_j=\xi.
\end{align}
The KKT inverse-difference transform $S_i = \frac{\beta_i}{\mu}({E}^{-1}_i-({E}_i + G^\hh_iW_i G_i)^{-1})$ continues to hold for the relaxed BC problem \eqref{BC:WSR prob:general:agg}; substituting it into \eqref{v-stationarity:1} gives
\begin{align}
\label{v-stationarity:2}
\mu\sum\nolimits_i\operatorname{Tr}(S_iQ_{j,\epsilon}) = \xi-\rho_j.
\end{align}
Multiplying both sides of \eqref{v-stationarity:2} by $v_j$ and using the complementary slackness $\rho_jv_j=0$ yields
\begin{align}
\mu\sum\nolimits_i\operatorname{Tr}(S_iQ_{j,\epsilon})v_j = \xi v_j.
\end{align}
Summing both sides over $j$ further gives
\begin{equation}
\label{xi}
\xi = \mu\sum\nolimits_i\operatorname{Tr}\bigl(S_iQ_{\epsilon}(\bm v)\bigr).
\end{equation}
We now obtain
\begin{align}
\sum\nolimits_i\operatorname{Tr}(S_iQ_{j,\epsilon}) &= \frac{\xi-\rho_j}{\mu}\le \frac{\xi}{\mu}\notag\\
&= \sum\nolimits_i\operatorname{Tr}\bigl(S_iQ_{\epsilon} (\bm v)\bigr)\le1,
\end{align}
where the first step uses \eqref{v-stationarity:2},
the second step uses $\rho_j\ge0$, the third step uses \eqref{xi}, and the last step uses the primal feasibility of $\bm S$ in the relaxed BC problem \eqref{BC:WSR prob:general:agg}. 
This verifies that
the optimal $\bm S$ for \eqref{BC:WSR prob:general:agg} is also optimal for the regularized BC weighted-sum-capacity problem \eqref{BC:WSR prob:general}.

\subsection{Limiting Solution}

Finally, we analyze the limiting process. 
Let $C_\epsilon$ denote the optimal objective value of problem \eqref{BC:WSR prob:general} for $\epsilon>0$, and let $C_0$ denote its unregularized counterpart with $\epsilon=0$. 

Assume that $C_0<\infty$. 
Since the feasible set of $\bm S$ in \eqref{BC:WSR prob:general} expands monotonically as $\epsilon\downarrow0$,
$C_\epsilon$ increases monotonically and is bounded above by $C_0$. Thus, the limit exists and satisfies $\lim_{\epsilon\downarrow0}C_\epsilon\leq C_0$. Conversely, given the optimal solution $\bm S^\star$ of the unregularized problem, we scale it as 
\begin{equation}
S_{i,\epsilon}=\frac{S_i^\star}{1+\epsilon t},\;\;\text{where}\;\, t=\sum_m \operatorname{Tr}(S^\star_m),
\end{equation}
so that $\bm S_\epsilon=\{S_{i,\epsilon}\}$ are positive semidefinite and satisfy the regularized constraints:
\begin{equation}
\sum\nolimits_i\operatorname{Tr}\bigl(
S_{i,\epsilon} Q_{j,\epsilon}(\bm v)\bigr)
=
\frac{\sum_i\operatorname{Tr}(S^\star_iQ_j)+\epsilon t}
     {1+\epsilon t}
\leq1.
\end{equation}
Denote by $F(\bm S)$ the objective function of \eqref{BC:WSR prob:general} with the algebraically redundant variable $\bm D$ eliminated:
\begin{multline}
F(\bm S) = \sum\nolimits_{i}\beta_i\log\Bigl|I_{N_i} + \sum\nolimits_{m>i} G_iS_mG^\hh_i + G_iS_iG^\hh_i\Bigr|\\
- \sum\nolimits_{i}\beta_i\log\Bigl|I_{N_i} + \sum\nolimits_{m>i} G_iS_mG^\hh_i\Bigr|.
\end{multline}
Since $\bm S_\epsilon$ is feasible for the regularized problem, $C_\epsilon\ge F(\bm S_\epsilon)$. Moreover, as $S_{i,\epsilon}\to S^\star_i$ for every $i$, the continuity of $F(\bm S)$ gives $\lim_{\epsilon\downarrow0}C_\epsilon\ge\lim_{\epsilon\downarrow0}F(\bm S_\epsilon)= F(\bm S^\star)=C_0$. Combining the two bounds gives
\begin{equation}
\lim_{\epsilon\downarrow0}C_\epsilon=C_0.
\label{eq:regularized_capacity_limit}
\end{equation}
Furthermore, 
an optimal solution $\bm S^\star$ for the unregularized case of problem \eqref{BC:WSR prob:general} can be recovered as
\begin{align}
\label{sol S unregularized:1}
S_i = \lim_{\epsilon_n\downarrow0}\frac{\beta_i}{\mu}\Bigl({E}^{-1}_i - {E}_{i+1}^{-1}\Bigr).
\end{align}

We remark that the capacity of the BC with generalized linear constraints can be unbounded,
i.e. $C_0 = \infty$. This happens when the constraints do not sufficiently bound the input covariance matrix to be finite. In the dual MAC, the corresponding noise covariance would be rank deficient, causing the MAC to also have infinite capacity in the limit of $\epsilon \to 0$. 

\section{Conclusion}
\label{sec:conclusion}

This paper develops a layer-wise Lagrangian interpretation of the
weighted BC-MAC duality. By treating the effective noise covariance of each DPC layer as an explicit variable in the weighted-sum-capacity BC problem, the KKT conditions of the BC and the reciprocal MAC problems are shown to have symmetric forms. This interpretation yields a KKT inverse-difference transform that recovers the optimal BC covariance matrices from the solution of the reciprocal MAC problem more simply than the classical transform. In the sum-capacity case, via a sensitivity argument, the layer-wise Lagrangian multipliers are shown to coincide with the diagonal blocks of the block-diagonal Lagrangian multiplier in the least-favorable-noise formulation. Finally, both the layer-wise Lagrangian interpretation and the KKT inverse-difference transform are extended to BC with generalized linear covariance constraints.

\newpage

\bibliographystyle{IEEEtran}
\bibliography{IEEEabrv,refs}

\end{document}